\documentclass{aa}
\usepackage{graphicx}
\usepackage{txfonts}
\usepackage{microtype}
\usepackage{multicol}
\usepackage[hidelinks,hypertexnames=false,hyperfootnotes=false]{hyperref}
\hypersetup{
  pdftitle={Rebrightening in GRB afterglows from density jumps encountered by coasting ejecta},
  pdfauthor={Jie Hu, Jin-Jun Geng, Hendrik J. van Eerten, Xue-Feng Wu}
}

\begin{document}

% Preprint layout for the bundled A&A class.
\journalname{Submitted to Astronomy \& Astrophysics}
\makeatletter
\renewcommand*\aa@manuscriptname{}
\renewcommand*\aa@textidlineempty{J. Hu et al.}
\renewcommand*\aa@numarticle{}
\renewcommand*\aa@pageof{\thepage}
\makeatother
\let\linenumbers\nolinenumbers

\title{Rebrightening in GRB afterglows from density jumps encountered~by~coasting~ejecta}
\titlerunning{Afterglow rebrightening during coasting}
\authorrunning{J. Hu et al.}
\author{J.~Hu\inst{1,2}\email{hujie@pmo.ac.cn}
    \and J.-J.~Geng\inst{1,3}\corrauth{jjgeng@pmo.ac.cn}
    \and H.~J.~van Eerten\inst{4}\email{hjve20@bath.ac.uk}
    \and X.-F.~Wu\inst{1,2,3}\corrauth{xfwu@pmo.ac.cn}}
\institute{Purple Mountain Observatory, Chinese Academy of Sciences, \mbox{Nanjing 210023, China}
    \and School of Astronomy and Space Sciences, University of Science and Technology of China, Hefei 230026, China
    \and State Key Laboratory of Radio Astronomy and Technology, Purple Mountain Observatory, Chinese Academy of Sciences, \mbox{Nanjing 210023, China}
    \and Department of Physics, University of Bath, Claverton Down, Bath BA2 7AY, UK}
\date{}

\abstract
    {Density jumps in the circumburst medium have been proposed to explain gamma-ray burst (GRB) multi-wavelength afterglow rebrightenings, although detailed calculations of Blandford--McKee (BM) decelerating blast waves generally yield a smooth transition instead of a rebrightening. However, recent studies reveal that some GRB jets possess low initial Lorentz factors (tens), delaying the BM phase. Moreover, density jumps remain occasionally invoked to explain anomalous afterglow fluctuations poorly explained by other models.}
    {We therefore investigate the interaction of density jumps with ejecta prior to deceleration.}
    {Using one-dimensional relativistic hydrodynamic simulations, we follow ejecta with initial Lorentz factors of several tens propagating through a stellar wind into a denser interstellar-like medium, and calculate the multi-band emissions.}
    {Upon encountering the density jump, a second reverse shock propagates back through the shocked materials and interacts with the compressed ejecta layer. The resulting transmitted shock enters the ejecta, while the reflected shock transfers energy toward the decelerated front, re-accelerating the forward-shocked fluid. This process produces a delayed optical peak and a longer-lived radio enhancement, accompanied by a shallower X-ray decline. The optical peak is dominated by material swept up beyond the jump, whereas reverse-shocked material contributes primarily at radio wavelengths. We find that the optical recovery morphology is highly sensitive to the density contrast, varying from broad plateaus to distinct bumps.}
    {These works illustrate how interactions with density jumps during the coasting phase naturally give rise to chromatic rebrightenings in GRB afterglows.}

\maketitle
\nolinenumbers
\raggedbottom

\section{Introduction}
\label{sec:introduction}

Gamma-ray bursts (GRBs) arise from the collapse of massive stars or the mergers of compact objects, which launch relativistic outflows into their surroundings \citep{Eichler98,Woosley99,Piran99,KumarZhang15}. As these outflows sweep up the surrounding medium, shock-accelerated electrons produce the long-lived emission known as the afterglow \citep{Piran99,SariPiranNarayan98}. Observations with \textit{Swift} \citep{Gehrels04,Burrows05} have revealed X-ray flares and extended shallow-decay phases \citep{Zhang06,Tang19}, while optical monitoring shows flares, plateaus and broad rebrightenings \citep{Liliang12,Liang2013,Kann24}.

The properties of the circumburst medium play a crucial role in shaping the observed afterglow emission. Early studies of GRB afterglows primarily modeled the surrounding medium as a uniform, constant-density interstellar medium (ISM) \citep[e.g.,][]{SariPiranNarayan98}. Subsequently, as the connection between long-duration GRBs and massive stars was established, the environment was widely modeled as a stellar wind with a radially declining density \citep{Dai98,Chevalier00,Wu03,Zou05,vanMarle06}. 
Recent investigations have increasingly focused on the natural transition between these two profiles. Beyond the wind-termination shock, the stellar wind naturally transitions into a flatter, ISM-like profile. The exact structure and transition radius depend on the progenitor's mass-loss history and the surrounding gas. Population modeling of wind-blown bubbles links these termination radii to the observed diversity of wind-like and uniform environments inferred from afterglows \citep{Chrimes2022}. 
Observations also support this composite picture, with joint modeling of brightest burst GRB 221009A favoring a wind-like medium at small radii and an ISM-like profile farther out in its radio angular-size evolution and multi-wavelength afterglow \citep{Geng221009A}.
These wind-to-ISM transitions offer an ideal physical context for investigating how the environment shapes afterglow emission.

Whether a blast wave encountering a density increase can produce an observable bump remains a long-standing question. 
\citet{DaiLu02} calculated the forward shock and reverse shock emission generated by a density jump and predicted optical rebrightening for sufficiently large contrast. \citet{DaiWu03} applied this picture to the afterglow of GRB~030226, interpreting its brightening as an encounter with denser gas outside a stellar wind. The emission from a blast wave crossing a wind-termination shock was also studied by \citet{PeerWijers06}. 
However, these pronounced responses derived from analytical and simplified dynamical treatments were substantially weakened by later calculations that resolved the shocked flow and accounted for light-travel-time effects \citep{NakarGranot07,vanEerten09}. 
In particular, \citet{vanEerten09} found no optical bump when a Blandford--McKee (BM) blast wave \citep{BlandfordMcKee76} crossed a wind-termination density jump, and jet simulations by \citet{Gat13} also yielded smooth responses. This absence of pronounced features arises because, although the blast wave sweeps up more particles after the density increase, it simultaneously decelerates, and light-travel delays smear the resulting emission over time.

The response to a density jump also depends on the state of the ejecta at the encounter. \citet{SariPiran95} noted that a disturbance generated by an external density jump can reflect back from the shell. \citet{MelianiKeppens07} resolved the structure of a decelerating relativistic outflow as it crossed a wind termination shock before reaching BM self-similarity. Using a semi-analytical approach, \citet{Geng14} distinguished material processed before and after an early density encounter, finding short plateaus rather than large late-time bumps under typical conditions. Additionally, calculations of blast waves crossing massive circumstellar shells have yielded marked light-curve structures \citep{Mesler12}.

While violent flares in many GRB afterglows have been widely attributed to late-time central engine activity \citep{Kumar08,Wu13} or interactions between distinct shells ejected within the prompt phase \citep{SunTR24,Geng25,Akl26,FuSY26,Shi26},
such scenarios struggle to explain the rapid, low-amplitude fluctuations observed in some afterglows that lack clear evidence for distinct jet components.
Recently, \citet{Zhou2026} explored a coasting outflow crossing from a stellar wind into a denser external medium to explain the optical brightening features in GRB 241217B/EP~241217a. 
While this interpretation reproduced the general features of the light curve, it left notable discrepancies in the spectrum. 
This inevitably prompts us to reconsider what the key observational signatures or expected features of a density jump truly are.
Coupled with the increasingly frequent identification of slow outflows (with initial Lorentz factors of a few tens) in GRBs (e.g., GRB~060729; \citealp{Geng25}), the physical conditions for such early encounters are highly favorable. This motivates us to systematically investigate such early encounters.

We investigate whether a density jump encountered during coasting can produce an observable afterglow rebrightening. Using one-dimensional relativistic hydrodynamic simulations, we track a cold shell with an initial Lorentz factor of approximately 60 as it sweeps up a stellar wind and crosses a density transition located well inside the nominal deceleration radius. We compute the resulting radio, optical, and X-ray light curves from the evolving electron populations, explicitly isolating the emission contributions from material processed by different shocks. By comparing these results with a continuous-wind control case, we examine how the multiband signatures of the rebrightening depend on the density contrast and the shock microphysical parameters.

The structure of this paper is organized as follows. Section~\ref{sec:model} describes the numerical model and initial conditions, followed by the hydrodynamic evolution presented in Sect.~\ref{sec:dynamics}. The radiation transfer method and multiband light curves are detailed in Sects.~\ref{sec:radiation} and \ref{sec:results}. In Sect.~\ref{sec:discussion}, we discuss the physical origin and observational implications of the rebrightening, including an analytical estimate of the reverse-shock emission. Finally, we summarize our conclusions in Sect.~\ref{sec:conclusions}.

\begin{figure*}[t]
\centering
\includegraphics[width=\linewidth]{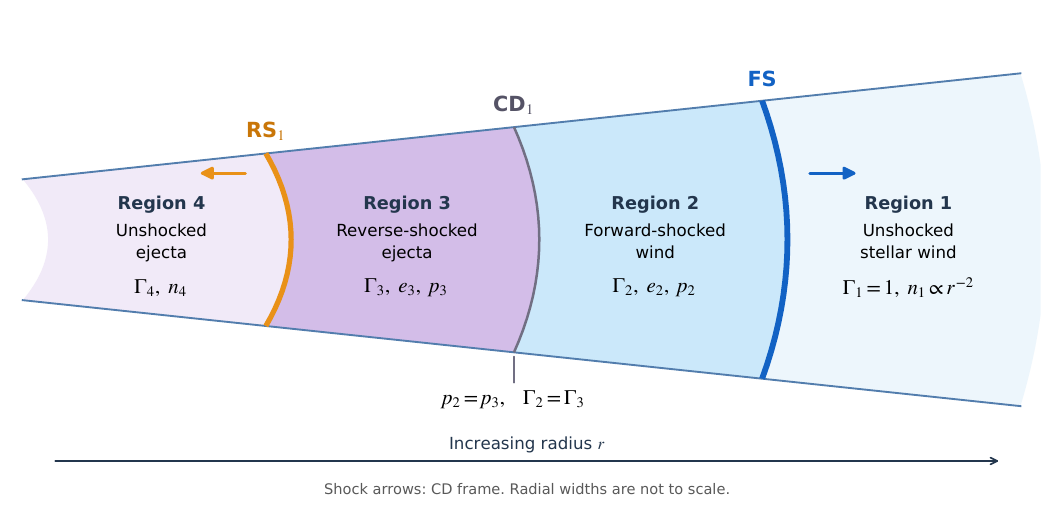}
\caption{Reference four-region structure formed when the cold shell begins to sweep up the wind, used to relate its initial parameters to the speed of the forward-shocked fluid. Region 1 is the unshocked external medium, region 2 the shocked wind behind the FS, region 3 the ejecta shocked by the initial reverse shock RS$_1$, and region 4 the unshocked shell. CD$_1$ separates regions 2 and 3. Pressure and radial velocity are continuous across the contact. The cone represents a radial jet sector; arrows at the shocks indicate propagation in the contact-discontinuity frame. Radial widths are not to scale. Density, internal energy density and pressure in the schematic are comoving quantities.}
\label{fig:initial}
\end{figure*}

\section{Physical model and numerical method}
\label{sec:model}
\subsection{A coasting shell encountering a density jump}
\label{sec:environment}

We consider the radial motion of a cold shell with isotropic-equivalent kinetic energy $E_{\rm iso}$ and initial Lorentz factor $\Gamma_4$ through a stellar wind. At a radius $R_{\rm T}$ from the central engine, the wind gives way to a denser uniform medium. The external proton number density is
\begin{equation}
n_{\rm ext}(r)=
\begin{cases}
A r^{-2},&r<R_{\rm T},\\
\eta A R_{\rm T}^{-2},&r\ge R_{\rm T},
\end{cases}
\label{eq:1}
\end{equation}
where $A=3\times10^{35}A_*\,\mathrm{cm^{-1}}$ is the wind normalization, proportional to the stellar mass-loss rate divided by the wind speed \citep{Chevalier00}, and $\eta$ is the density contrast at the transition. We assume one electron per proton, so $\rho_{\rm ext} \simeq m_p n_{\rm ext}$. The profile idealizes the density increase and flattening as freely expanding wind passes through its termination shock into a region of shocked wind.

Motivated by the coasting-outflow interpretation of EP241217a \citep{Zhou2026}, we adopt a low-density stellar wind with $A_*=0.02$ and prescribe $R_{\rm T}=2.5\times10^{17}\,\mathrm{cm}$ independently (Table~\ref{tab:physical}). We use a fourfold density jump, as in the wind-termination model of \citet{vanEerten09}, to illustrate the wave interaction. Density contrasts of $\eta=20,50$ and 100 explore stronger, idealized transitions. For each contrast we compare the encounter with the same shell propagating through a continuous stellar wind.

The nominal wind deceleration radius is
\begin{equation}
R_{\rm dec}\simeq
\frac{E_{\rm iso}}{4\pi m_p A c^2\Gamma_4^2}.
\label{eq:2}
\end{equation}
A low-density wind supplies less mass per unit radius and increases the nominal deceleration radius. A smaller initial Lorentz factor also moves the deceleration scale outwards, since $R_{\rm dec}\propto\Gamma_4^{-2}$ at fixed energy and wind density. For the adopted parameters, $R_{\rm T}/R_{\rm dec}\simeq0.59$. The encounter occurs inside the nominal deceleration radius, and the simulated flow is still coasting at the transition (Sect.~\ref{sec:acceleration}).

\begin{table}
\caption{Shell and external-medium parameters.}
\label{tab:physical}
\centering
\setlength{\tabcolsep}{4pt}
\begin{tabular*}{\columnwidth}{@{\extracolsep{\fill}}lll@{}}
\hline\hline
Quantity & Symbol & Value \\
\hline
Isotropic-equivalent kinetic energy & $E_{\rm iso}$ & $1.9\times10^{53}$ erg \\
Initial shell Lorentz factor & $\Gamma_4$ & $62.4$ \\
Reference downstream factor & $\Gamma_{\rm ref}$ & $51.3$ \\
Initial shell width (laboratory) & $\Delta_{\rm init}$ & $5.5\times10^{12}$ cm \\
Initial pressure ratio & $p'_4/(\rho'_4c^2)$ & $10^{-3}$ \\
Initial radius & $R_{\rm init}$ & $10^{16}$ cm \\
Wind parameter & $A_*$ & $0.02$ \\
Transition radius & $R_{\rm T}$ & $2.5\times10^{17}$ cm \\
Density contrast & $\eta$ & $4,20,50,100$ \\
\hline
\end{tabular*}
\tablefoot{$\Gamma_{\rm ref}$ is the reference Lorentz factor chosen for the shocked fluid during wind sweep-up; $\Delta_{\rm init}$ follows from Eq.~\eqref{eq:initialclosure}. Displayed values are rounded.}
\end{table}

\subsection{Constructing the initial shell}
\label{sec:initial}

We begin with a cold shell in the coasting phase, after thermal acceleration has converted most of its internal energy into bulk kinetic energy \citep{KobayashiPiranSari99}. Following the flow from the much smaller fireball scale to the density encounter would require a large radial and temporal dynamic range \citep{MelianiKeppens07}. Initializing the coasting shell concentrates the calculation on wind sweep-up and the subsequent interaction with the density transition.

At $R_{\rm init}=10^{16}\,\mathrm{cm}$ the grid contains a nearly uniform cold shell, preceded by the stellar wind and followed by dilute material. We set $p'_4=10^{-3}\rho'_4c^2$ and join the shell smoothly to its surroundings. Once the reverse shock has crossed the shell, the low pressure at its rear allows the shocked ejecta to expand.

Afterglow modeling constrains the bulk Lorentz factor of the emitting fluid behind the forward shock. The initial condition requires the Lorentz factor and width of the cold ejecta that will produce that flow. As the shell begins to sweep up the stellar wind, a forward shock (FS) accelerates the wind and a reverse shock (RS$_1$) decelerates the ejecta. Across their common contact (CD$_1$), the shocked wind and ejecta have the same velocity and pressure. In Fig.~\ref{fig:initial} these are regions 2 and 3, between the unshocked wind (region 1) and cold ejecta (region 4). In the reference four-region solution for the coasting phase, the downstream Lorentz factor $\Gamma_2=\Gamma_3$ is nearly steady and lies below the cold-shell value $\Gamma_4$. The FS front itself propagates faster than its downstream fluid. Subscript 2 on a wave or contact will denote a structure formed at the subsequent density encounter.

Modelling of individual GRBs motivates considering outflows with Lorentz factors of several tens \citep{Geng25,Zhou2026}. We use the four-region solution illustrated in Fig.~\ref{fig:initial} to determine the initial properties of the cold shell. We take $\Gamma_2=\Gamma_3=\Gamma_{\rm ref}=51.3$ as the common Lorentz factor of the shocked wind and ejecta, and adopt a characteristic source-frame photon arrival time of a few hundred seconds for RS$_1$ crossing. For a given energy and wind density, these two quantities constrain the Lorentz factor, width and density of the unshocked ejecta \citep{SariPiran95,Kobayashi00,Zou05}.

At radius $R$ from the central engine, a shell of laboratory-frame width $\Delta_{\rm lab}\ll R$ has rest mass $M$ and comoving rest-mass density $\rho'_4$ related by
\begin{equation}
M=4\pi R^2\Gamma_4\Delta_{\rm lab}\rho'_4
\simeq\frac{E_{\rm iso}}{\Gamma_4c^2}.
\label{eq:3}
\end{equation}
Primes denote comoving quantities, with $n'_i$ the proton number density in region $i$ and $n_1=n_{\rm ext}(R)$ for the stationary wind. For a cold upstream and an adiabatic index of $4/3$, the jump conditions give $n'_2=(4\Gamma_3+3)n_1$ and $n'_3=(4\Gamma_{34}+3)n'_4$, with internal energy densities $e'_2=(\Gamma_3-1)n'_2m_pc^2$ and $e'_3=(\Gamma_{34}-1)n'_3m_pc^2$. Here $e'$ excludes rest-mass energy, $\Gamma_2=\Gamma_3$, and $\Gamma_{34}=\Gamma_3\Gamma_4(1-\beta_3\beta_4)$, where $\beta_i=(1-\Gamma_i^{-2})^{1/2}$. Pressure balance then fixes the shell-to-wind density ratio and, through the shell mass, its width:
\begin{equation}
\begin{aligned}
f\equiv\frac{n'_4}{n_1}
 &=\frac{(\Gamma_3-1)(4\Gamma_3+3)}{(\Gamma_{34}-1)(4\Gamma_{34}+3)},\\
\Delta_{\rm lab}&=\frac{M}{4\pi m_p A\Gamma_4 f}
 \simeq\frac{E_{\rm iso}}{4\pi m_p A c^2\Gamma_4^2 f}.
\end{aligned}
\label{eq:initialclosure}
\end{equation}
The approximation uses $\Gamma_4\gg1$. In the wind, both upstream densities scale as $R^{-2}$ while the shell width remains approximately constant, allowing the shocked flow to maintain a nearly constant Lorentz factor during this stage.

\begin{figure*}[t]
\centering
\includegraphics[width=0.92\linewidth]{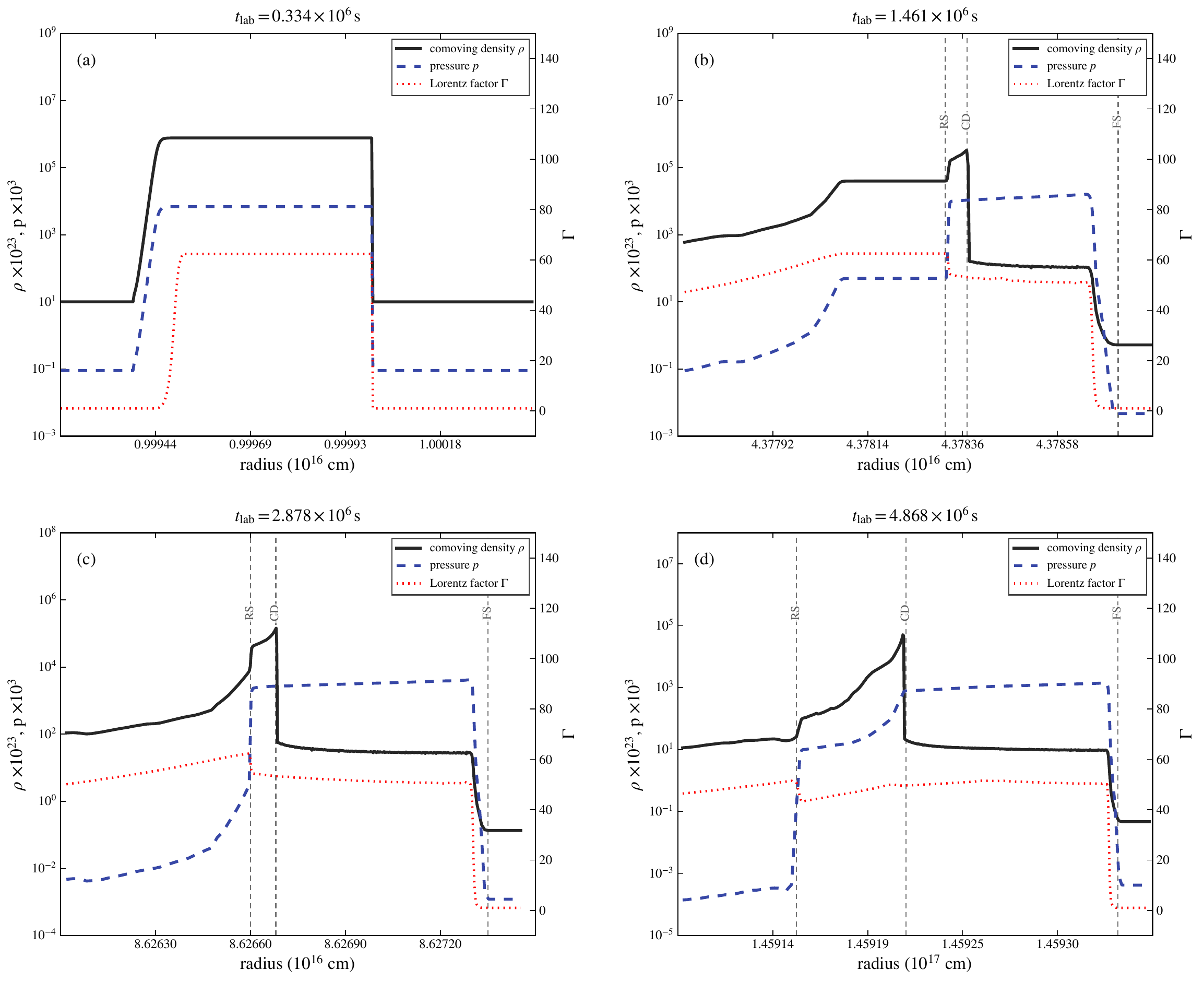}
\caption{Initial evolution of the finite shell. Panels (a)--(d) show the initial shell and its subsequent compression and rarefaction at $t_{\rm lab}=(0.334,1.461,2.878,4.868)\times10^6\,\mathrm{s}$, using the simulation laboratory clock. Black solid, blue dashed and red dotted curves denote comoving density, pressure and fluid Lorentz factor, respectively. Density and pressure are in units of $10^{-23}\,\mathrm{g\,cm^{-3}}$ and $10^{-3}\,\mathrm{erg\,cm^{-3}}$. RS$_1$ compresses ejecta behind CD$_1$ into a dense spike. After the shock reaches the rear edge, rarefaction gradually broadens the compressed layer.}
\label{fig:spike}
\end{figure*}

For each trial $\Gamma_4$, Eq.~\eqref{eq:initialclosure} gives the density and width that produce the chosen downstream speed. The reverse-shock crossing time then distinguishes a narrow shell from a wider one that could produce the same $\Gamma_2$. In the weak reverse-shock limit we estimate the laboratory crossing time and use the shell speed to obtain the corresponding arrival-time scale \citep{SariPiran95,Zou05},
\begin{equation}
 t_{\Delta,\rm lab}\simeq\frac{3}{\sqrt{14}}\Gamma_4\sqrt{f}\,
 \frac{\Delta_{\rm lab}}{c},\qquad
 t_{\Delta,\rm src}\simeq\frac{t_{\Delta,\rm lab}}{2\Gamma_4^2}.
\label{eq:crossing}
\end{equation}
Cosmological time dilation gives $t_{\Delta,\rm obs}=(1+z)t_{\Delta,\rm src}$. With $\Gamma_4=62.4$, Eqs.~\eqref{eq:initialclosure} and \eqref{eq:crossing} give $\Delta_{\rm init}\simeq5.5\times10^{12}\,\mathrm{cm}$ and $t_{\Delta,\rm src}\simeq3.3\times10^2\,\mathrm{s}$. The corresponding $\Gamma_{34}-1\simeq0.019$ and $f/\Gamma_4^2\simeq20$ place the shell in the thin-shell regime in the wind, with a Newtonian RS$_1$ \citep{Kobayashi00,Zou05}.

We initialize the cold shell with the Lorentz factor, width and density derived above, without imposing a pre-existing FS--CD$_1$--RS$_1$ structure. This simplification is justified by the small amount of external material swept up by $R_{\rm init}$. The wind mass enclosed within radius $R$ is $M_{\rm sw}=4\pi m_pAR$. At $R_{\rm init}$, this amounts to only 2.4 per cent of the characteristic deceleration mass $E_{\rm iso}/(\Gamma_4^2c^2)$ and 4 per cent of the wind mass enclosed within $R_{\rm T}$. As the shell sweeps up the stellar wind, the two shocks and the contact discontinuity develop self-consistently, allowing RS$_1$ to compress the ejecta well before the density encounter (Fig.~\ref{fig:spike}).

\begin{figure*}[t]
\centering
\includegraphics[width=\linewidth]{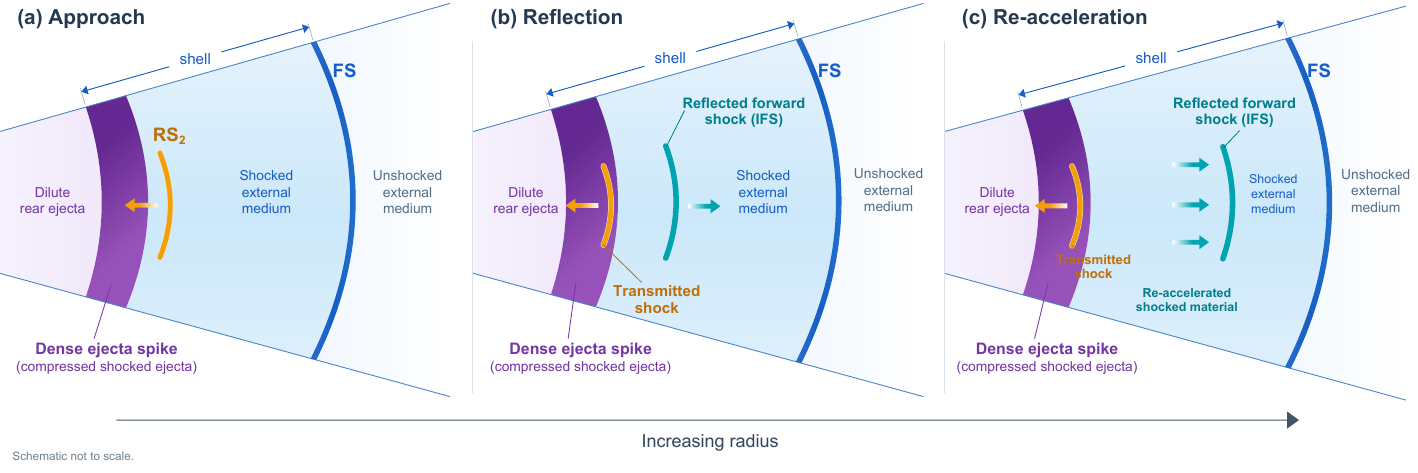}
\caption{Interaction of the second reverse shock with the density spike. The panels show RS$_2$ approaching the dense layer, the formation of transmitted and reflected branches, and the forward propagation of the reflected shock. Purple marks the dense ejecta and blue the shocked external medium. The FS is the outer forward shock, and the IFS is the reflected shock propagating towards it. In the final panel, the labelled re-accelerated material lies immediately behind the IFS. Arrows indicate propagation or acceleration relative to the local fluid. The geometry is schematic.}
\label{fig:reflection}
\end{figure*}

\subsection{Relativistic hydrodynamics}
\label{sec:hydro}

We evolve the shell with the moving-mesh code \textsc{gamma} \citep{Ayache2022}, whose Godunov finite-volume scheme employs an HLLC approximate Riemann solver \citep{MignoneBodo05}. Radial cell motion and adaptive splitting and merging concentrate resolution on compressed structures. The one-dimensional calculation begins with 400 radial cells in an outward-moving window. The number of cells across the shocked layer evolves with the mesh; the cell counts accompanying the profiles in Sect.~\ref{sec:reflection} indicate the resolution of this layer.

We locate shock fronts using the shock indicator $S_d$ and identify them from their time evolution and radial pressure and velocity profiles. CD$_1$ is located with the material tracer.

The hydrodynamic evolution uses an approximate Synge equation of state to describe the transition between non-relativistic and relativistic thermal motion. The fixed-$4/3$ relations in Sect.~\ref{sec:initial} set the initial shell density and width, while this equation of state determines the pressure during the subsequent shock and rarefaction evolution. The fluid is unmagnetized and evolves adiabatically, without radiative feedback on its dynamics. Electron cooling is treated separately in the radiation calculation (Sect.~\ref{sec:electrons}). We evolve the radial flow to resolve the shock interactions during coasting, when relativistic motion restricts transverse communication. For the radiation calculation, this solution is assigned to a uniform top-hat jet viewed along its axis. The choice of opening angle and its effect on the light curves are discussed in Sect.~\ref{sec:observer} and Appendix~\ref{app:angles}.

\section{Dense ejecta and wave interactions}
\label{sec:dynamics}
\subsection{Compression and rear-edge rarefaction}
\label{sec:spike}

The initial interaction with the wind produces the FS and the reverse shock RS$_1$. The ejecta are much denser than the shocked wind, so a weak reverse shock suffices to bring them into pressure balance across CD$_1$. As RS$_1$ crosses the shell, it compresses the ejecta into a narrow layer behind CD$_1$ (Fig.~\ref{fig:spike}). We refer to this dense shocked-ejecta layer as the density spike.

Once RS$_1$ reaches the rear edge, the dilute material behind the shell no longer supports the pressure of the compressed ejecta. A rarefaction propagates into the layer, which broadens as its peak density falls. The expansion proceeds on the sound-crossing time \citep{SariPiran95,Kobayashi00}. Figure~\ref{fig:spike} follows this compression and broadening before the density encounter. The post-encounter profiles in Sect.~\ref{sec:reflection} show that a distinct dense layer survives to interact with the newly generated reverse shock.

By the time the flow reaches the density jump, RS$_1$ has crossed the main body of the cold shell. Shocked wind lies between the dense ejecta and the FS, with dilute material behind the ejecta. Across the ejecta--wind contact, the density changes sharply while pressure and velocity remain nearly continuous. A reverse disturbance entering the shell therefore encounters a large increase in inertia at this contact.

Dense ejecta structures also appear in simulations with different initial conditions. In the one-dimensional profiles evolved from a hot fireball by \citet{Ayache2022}, a narrow density peak has no corresponding Lorentz-factor discontinuity (their fig.~11). The shell-collision simulations of \citet{Vlasis2011} likewise show a dense ejecta remnant after reverse-shock crossing (their fig.~1).

\begin{figure}[tb]
\centering
\includegraphics[width=\columnwidth]{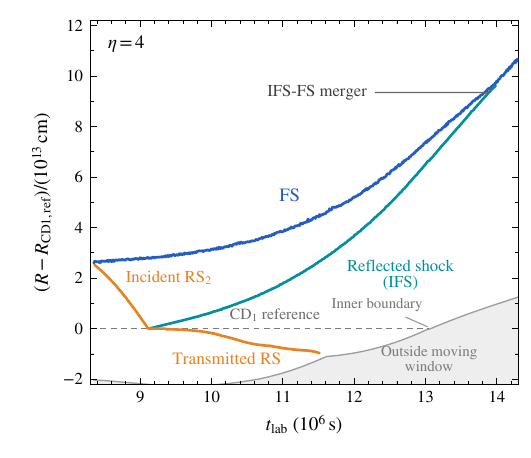}
\caption{Shock trajectories for $\eta=4$, from the encounter to the IFS--FS merger. Orange traces the incident RS$_2$ and the transmitted reverse shock. Teal and blue mark the IFS and the FS. The pale blue band spans the detected FS layer. The grey curve is the inner boundary of the moving window, with the uncovered domain shaded below it. The RS trace ends near the inner boundary after the transmitted shock has crossed the dense spike and entered the dilute material behind the shell. The horizontal dashed line is the zero-separation reference defined by CD$_1$. The measured CD$_1$ position supplies this reference until $t_{\rm lab}\simeq1.31\times10^7\,\mathrm{s}$; thereafter it continues at a constant velocity fitted to the last fully covered segment. Trajectories are median-binned for display.}
\label{fig:trajectories}
\end{figure}

\begin{figure*}[t]
\centering
\includegraphics[width=0.92\linewidth]{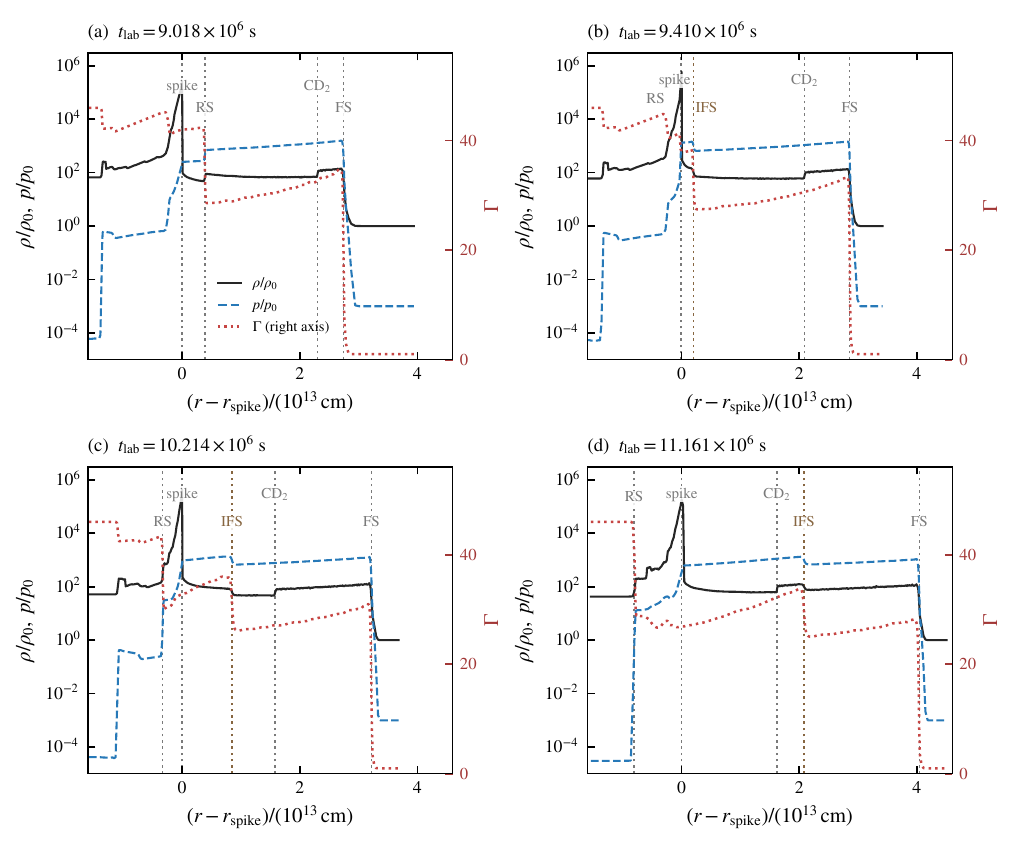}
\caption{Four radial profiles of the RS$_2$--spike interaction for $\eta=4$. Black and blue curves show normalized density and pressure on the logarithmic left axis; red curves show fluid Lorentz factor on the right axis. Radius is measured relative to the spike at each time. The vertical lines mark the spike, the reverse shock (RS), CD$_2$, the forward shock (FS) and the reflected branch (IFS). The label RS denotes the incident branch in the first panel and the branch transmitted into the ejecta thereafter. In the last panel, the IFS has crossed CD$_2$ and is travelling towards the FS. The normalization is $\rho_0=6.42\times10^{-25}\,\mathrm{g\,cm^{-3}}$ and $p_0=\rho_0c^2$. The CD$_2$--FS region is covered by approximately 42, 74, 139 and 190 radial cells at the four displayed times.}
\label{fig:profiles}
\end{figure*}

\subsection{Reflection at the dense ejecta}
\label{sec:reflection}

The dense ejecta layer persists as the outflow coasts towards the density jump. When the forward shock encounters the jump, the forward flow decelerates and a second reverse shock, RS$_2$, propagates through the previously shocked wind towards the dense ejecta. CD$_2$ separates this reprocessed wind from material swept up beyond the jump. The interaction with the dense ejecta is illustrated in Fig.~\ref{fig:reflection}, and the wave trajectories are shown in Fig.~\ref{fig:trajectories}. The decreasing separation of RS$_2$ from CD$_1$ follows its approach to the dense layer.

\begin{figure}[tb]
\centering
\includegraphics[width=\linewidth]{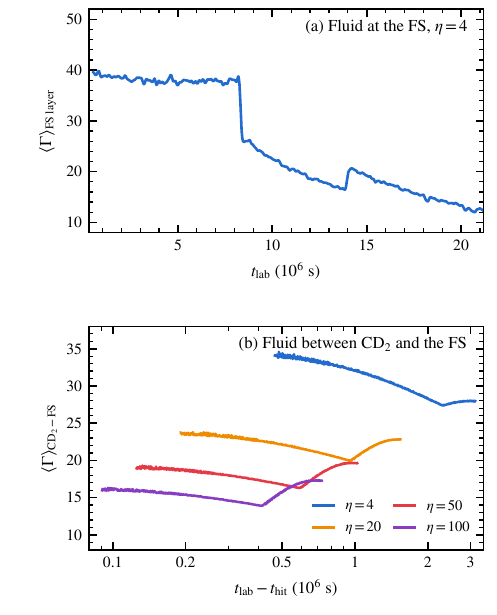}
\caption{Fluid Lorentz factors at the forward shock and in the layer behind it. Both panels weight cells by $\rho'_i\Delta V_{{\rm lab},i}$, the comoving rest-mass density times the laboratory cell volume. Top: cells selected by the shock indicator $S_d$ at the FS in the fourfold encounter, shown from the settled coasting phase ($t_{\rm lab}=5\times10^5\,\mathrm{s}$) through the IFS--FS merger and subsequent decline. The curve is median-binned and smoothed for display. Bottom: the entire newly shocked external layer between CD$_2$ and the FS, starting when the two boundaries can be distinguished. Time in the lower panel is measured from the encounter.}
\label{fig:dynamics}
\end{figure}

When RS$_2$ encounters the dense layer, the interaction produces a shock transmitted into the ejecta and a reflected shock propagating towards the front (Fig.~\ref{fig:reflection}). We refer to the latter as the internal forward shock (IFS). The two branches separate on opposite sides of CD$_1$ in Fig.~\ref{fig:trajectories}. Their identification is supported by the radial profiles in Fig.~\ref{fig:profiles}: the transmitted branch enters the dense ejecta, while the reflected branch appears as a pressure and velocity jump moving out through the shocked wind. The dense ejecta offer greater inertia to the incident disturbance: the transmitted shock penetrates the layer slowly relative to the ejecta, while the pressure rise drives a compression towards the FS. The same type of reflection occurs when a reverse shock encounters dense ejecta formed by internal collisions \citep{LambertsDaigne18,Ayache2020}. Both branches move outwards in the laboratory frame, with the transmitted shock propagating backwards relative to the ejecta.

By the last profile in Fig.~\ref{fig:profiles}, the transmitted shock has crossed the dense spike and entered the dilute rear material, while the IFS has crossed CD$_2$ and is travelling through the newly shocked external medium. The reduced upstream particle supply in the dilute rear material weakens fresh RS injection. Behind the IFS, the pressure and Lorentz factor exceed those of the material ahead, showing the acceleration produced by the reflected compression. The longer trajectory in Fig.~\ref{fig:trajectories} follows the IFS as it closes the remaining distance to the FS and merges with it at $t_{\rm lab}\simeq{1.4\times10^7\,\mathrm{s}}$.

\subsection{Deceleration and recovery of the forward flow}
\label{sec:acceleration}

In the fourfold encounter, the mean fluid Lorentz factor near the FS drops from about 40 during coasting to about 16 after the jump, then recovers to about 21 around the time the IFS reaches the FS (Figs.~\ref{fig:trajectories} and \ref{fig:dynamics}). The upper panel of Fig.~\ref{fig:dynamics} averages cells selected by $S_d$ across the numerically broadened front. The reference $\Gamma_{\rm ref}$ in Sect.~\ref{sec:initial} describes the common downstream motion in the idealized four-region solution. The higher pressure and faster flow behind the IFS in Fig.~\ref{fig:profiles} show how the reflected shock accelerates the fluid as it passes.

The lower panel of Fig.~\ref{fig:dynamics} shows the mean Lorentz factor of the shocked external medium between CD$_2$ and the FS. With increasing density contrast, the mean falls to a lower minimum and starts to recover sooner after the encounter, as measured in the laboratory frame. For $\eta=4$, the layer mean starts to rise as the IFS crosses CD$_2$, before the reflected shock reaches the FS (Figs.~\ref{fig:trajectories} and \ref{fig:profiles}).

\begin{figure*}[t]
\centering
\includegraphics[width=\linewidth]{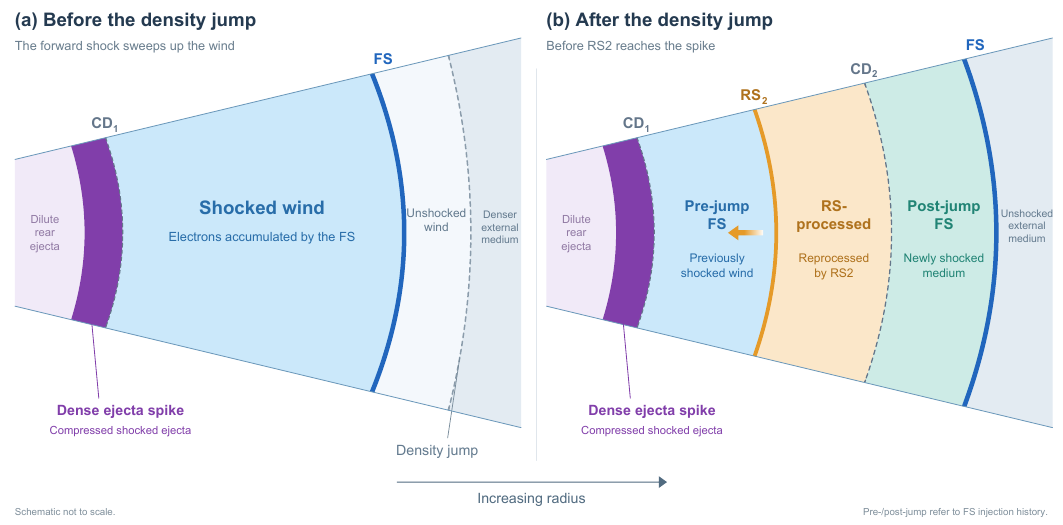}
\caption{Origins of the emitting material. Left: shocked wind and ejecta before the density encounter. Right: the flow after the density jump, before RS$_2$ reaches the dense ejecta. The three emitting regions contain previously shocked wind yet to be reprocessed by RS$_2$ (light blue, CD$_1$--RS$_2$), wind already reprocessed by RS$_2$ (orange, RS$_2$--CD$_2$), and material newly swept up by the FS beyond the jump (green, CD$_2$--FS). Purple denotes dense ejecta.}
\label{fig:origins}
\end{figure*}

\section{Multi-wavelength radiation}
\label{sec:radiation}
\subsection{Emission regions and electron cooling}
\label{sec:electrons}

We adapt the time-dependent electron treatment of \citet{Geng18a} to follow the spectrum as the shocks inject fresh electrons and older electrons radiate in the evolving magnetic field. Synchrotron cooling makes the X-ray emission sensitive to recent injection, while the radio emission can retain a contribution from electrons injected earlier \citep{vanEertenWijers09,vanEerten2010}.

The pressure and fluid Lorentz factor vary relatively little over extended parts of the shocked regions in Fig.~\ref{fig:profiles} and change sharply across the waves. We therefore follow separate electron populations in representative states that preserve these differences. Calculations of wind-termination encounters show the importance of resolving the downstream structure for the optical response \citep{vanEerten09}. Previous \textsc{gamma} calculations treat cooling locally by evolving the energy bounds of an electron power law in each fluid element \citep{Ayache2022,KunduVanEerten2026}. We evolve each electron population using the constrained interpolation profile (CIP) method described by \citet[appendix~A]{Geng18a}. The electron Lorentz factor is sampled at 300 logarithmically spaced points between 1 and $2\times10^7$. Doubling the number of grid points changes the total flux density by less than 0.6 per cent in all three bands over 3.5--40~ks for all five models. Extending the upper grid boundary to $10^8$ at fixed injection cut-off leaves the light curves unchanged.

Figure~\ref{fig:origins} shows the origins of the three components. The previously shocked wind between CD$_1$ and RS$_2$ supplies the pre-encounter component. The RS-related component includes wind reprocessed by RS$_2$ and ejecta subsequently processed by the transmitted shock. Material swept up beyond the jump between CD$_2$ and the FS supplies the post-encounter component. The total flux is
\begin{equation}
F_{\nu,\rm tot}=F_{\nu,\rm pre}+F_{\nu,\rm RS}+F_{\nu,\rm post},
\label{eq:12}
\end{equation}
The pre-encounter component retains the electrons injected by the FS before the jump. It receives no further injection, and its emitting fraction decreases as RS$_2$ advances. For the RS-related component, the flux of accelerated particles through RS$_2$ and its transmitted branch sets the supply of new electrons, and the dissipated energy sets their injection energy. This population evolves in the representative state of the reprocessed external material. The FS injects electrons into the post-encounter component, which retains its injection history and evolves in the representative downstream state within the window. The reflected compression changes the field and bulk motion of the shocked material.

Synchrotron losses depend strongly on electron energy, while expansion also reduces the electron energies through adiabatic cooling.

For component $i$, the accumulated electron distribution $\widetilde N_i$ obeys
\begin{equation}
\begin{aligned}
 \frac{\partial\widetilde N_i}{\partial t'}+
 \frac{\partial}{\partial\gamma_e}(\dot\gamma_{e,i}\widetilde N_i)&=Q_i,\\
 \dot\gamma_{e,i}&=\dot\gamma_{e,\rm syn,i}+\dot\gamma_{e,\rm ad,i},\\
 \dot\gamma_{e,\rm syn,i}&=-\frac{\sigma_T B_i'^2}{6\pi m_ec}\gamma_e^2,
\end{aligned}
\label{eq:13}
\end{equation}
where $\widetilde N_i$ is the number per unit electron Lorentz factor, $Q_i$ is the injection rate per unit comoving time and electron Lorentz factor, and $dt'=dt_{\rm lab}/\Gamma_i$. The term $\dot\gamma_{e,\rm ad,i}$ denotes the adiabatic energy-loss rate associated with the expansion of component $i$ \citep{Nava2013,Geng18a}. Emission from the previously shocked wind uses $N_{\rm pre}=f_{\rm pre}\widetilde N_{\rm pre}$, with $f_{\rm pre}$ the fraction not yet reprocessed by RS$_2$. The other components use their evolved distributions directly. The electron evolution includes synchrotron and adiabatic cooling. From the resulting electron distributions we calculate synchrotron emission, accounting for self-absorption, and synchrotron self-Compton (SSC) emission.

For the injecting components, we adopt a power-law injection spectrum, $Q_i\propto\gamma_e^{-p_e}$, between $\gamma_{m,i}$ and $\gamma_{\max,i}=10^7$. The normalization follows the accelerated particle flux through the shock. The earlier wind population has $Q_{\rm pre}=0$ after the encounter. The minimum injection energy and the representative magnetic field are specified by
\begin{equation}
\begin{aligned}
 \gamma_{m,i}&=1+\frac{p_e-2}{p_e-1}\frac{\epsilon_{e,i}}{\xi_{e,i}}\frac{\mathcal E_{{\rm diss},i}}{m_ec^2},\\
 B_i'&=(8\pi\epsilon_{B,i}\langle e'_i\rangle)^{1/2}.
\end{aligned}
\label{eq:14}
\end{equation}
Here $\xi_e$ is the accelerated fraction and $\mathcal E_{\rm diss}$ is the energy dissipated per baryon. For hot upstream material, reversible compression of the pre-existing thermal energy is subtracted approximately when estimating fresh dissipation. The small relative velocity across the weak RS gives a low random energy per electron in the comoving frame, even while the bulk flow remains relativistic. Equation~\eqref{eq:14} extends the usual minimum-energy prescription \citep{SariPiranNarayan98} into this regime. Low-energy injection requires a choice of electron distribution, as also discussed for deep-Newtonian afterglows by \citet{SironiGiannios13}; here we retain the power law in $\gamma_e$ specified above. In this regime, $\epsilon_e$ parametrizes the injection cutoff: the number-normalized power law does not have an exact electron energy fraction $\epsilon_e$. Table~\ref{tab:micro} lists the baseline parameters, with separate choices for FS and RS populations.

\begin{table}
\caption{Baseline radiation and viewing parameters.}
\label{tab:micro}
\centering
\setlength{\tabcolsep}{4pt}
\begin{tabular*}{\columnwidth}{@{\extracolsep{\fill}}llcc@{}}
\hline\hline
Quantity & Symbol & FS & RS-related \\
\hline
Electron index & $p_e$ & $2.28$ & $2.28$ \\
Electron energy parameter & $\epsilon_e$ & $0.30$ & $0.10$ \\
Magnetic energy fraction & $\epsilon_B$ & $10^{-2}$ & $10^{-3}$ \\
Accelerated fraction & $\xi_e$ & $1$ & $1$ \\
\hline
Jet half-opening angle & $\theta_j$ & \multicolumn{2}{c}{$0.2$ rad} \\
Viewing angle & $\theta_v$ & \multicolumn{2}{c}{$0$} \\
Redshift & $z$ & \multicolumn{2}{c}{$4.59$} \\
Luminosity distance & $D_L$ & \multicolumn{2}{c}{$1.34\times10^{29}$ cm} \\
\hline
\end{tabular*}
\tablefoot{FS microphysics applies to the previously shocked wind, the external medium swept up beyond the jump and the wind control. Geometry and distance are common to all populations.}
\end{table}
\begin{figure*}[t]
\centering
\includegraphics[width=\linewidth]{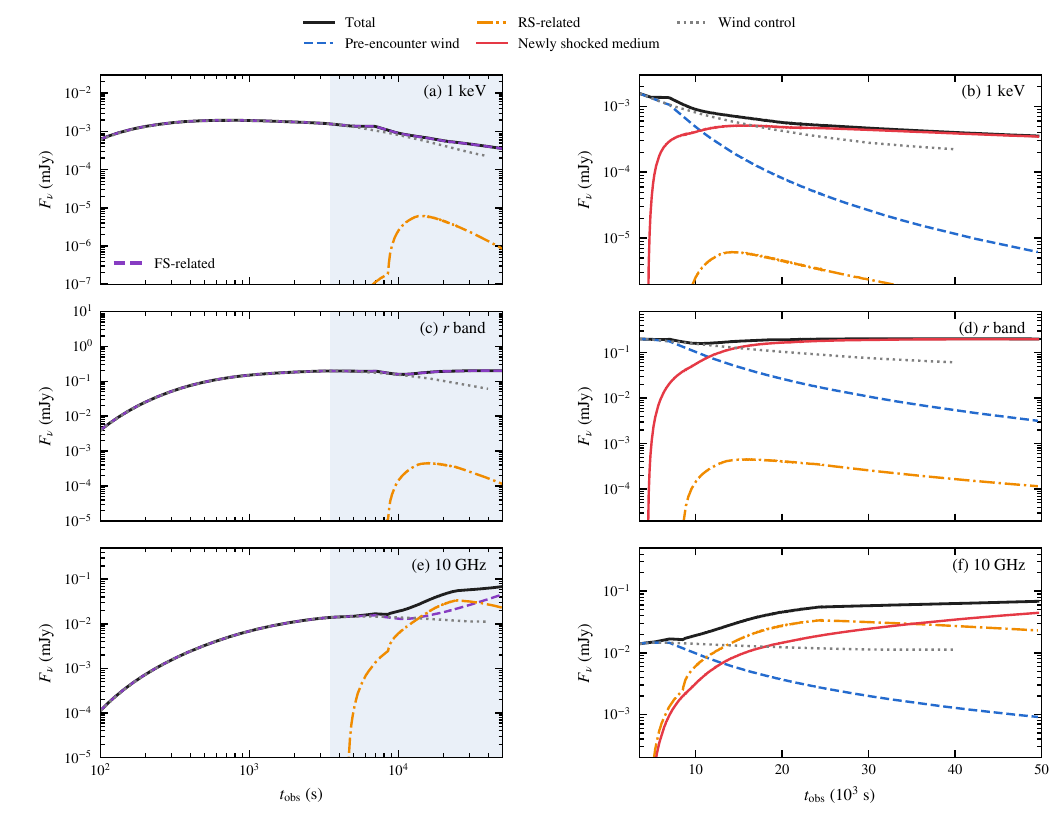}
\caption{Multiband response for $\eta=4$. Left: the evolution from 100 s to 50 ks, separating the FS-related sum from RS-related emission. Right: the encounter interval resolved into previously shocked wind, RS-related material and material swept up beyond the jump. Black is the total and grey dotted curves give the wind control through 40 ks. Blue, orange and red identify the three populations in the order just listed; the purple dashed curve at left is the FS-related sum. The shaded interval at left corresponds to the right-hand panels. Both axes at left and the flux axes at right are logarithmic. RS-related denotes emission associated with RS$_2$.}
\label{fig:overview}
\end{figure*}

\subsection{Observed emission}
\label{sec:observer}

At each laboratory time, we assign the emission of each population to a thin surface at its density-weighted radius
\begin{equation*}
R_i=\frac{\sum_{j\in i}\rho'_j\Delta V_j r_j}{\sum_{j\in i}\rho'_j\Delta V_j},
\qquad \Delta V_j\simeq4\pi r_j^2\Delta r_j,
\end{equation*}
where the sum runs over the cells in the representative region and $\Delta V_j$ is the laboratory-frame volume of cell $j$. We integrate over a uniform jet of half-opening angle $\theta_j=0.2$ rad, viewed on-axis. Here $\theta$ is the angle between the local radial velocity and the observer's direction, so $0\leq\theta\leq\theta_j$. For a photon emitted at laboratory time $t_{\rm lab}$ and radius $R_i$, the observer time and Doppler factor are given by
\begin{equation}
\begin{aligned}
 t_{\rm obs}&=(1+z)\left(t_{\rm lab}-\frac{R_i\cos\theta}{c}\right),\\
 \delta_i&=[\Gamma_i(1-\beta_i\cos\theta)]^{-1}.
\end{aligned}
\label{eq:15}
\end{equation}
We evaluate the comoving spectrum at $\nu'=(1+z)\nu/\delta_i$ and integrate the Doppler-transformed emission over directions and emission times that contribute at the same observer time \citep{vanEertenWijers09}. Photons emitted earlier at larger angles can arrive together with photons emitted later near the line of sight, and electrons injected earlier can continue to contribute to the emission.

We calculate flux densities at 1 keV, at the representative optical $r$-band frequency $4.8\times10^{14}\,\mathrm{Hz}$ and at 10 GHz. The adopted distance and redshift are in Table~\ref{tab:micro}; the model spectra are intrinsic, before extinction and intergalactic absorption. The wind control uses the same radiation parameters, geometry and time origin. Our opening angle places the bright central emission well inside the jet edge during the encounter. Appendix~\ref{app:angles} compares this geometry with narrower cones on the same radial flow, with a matched wind control for each angle.

\begin{figure}[tb]
\centering
\includegraphics[width=\linewidth]{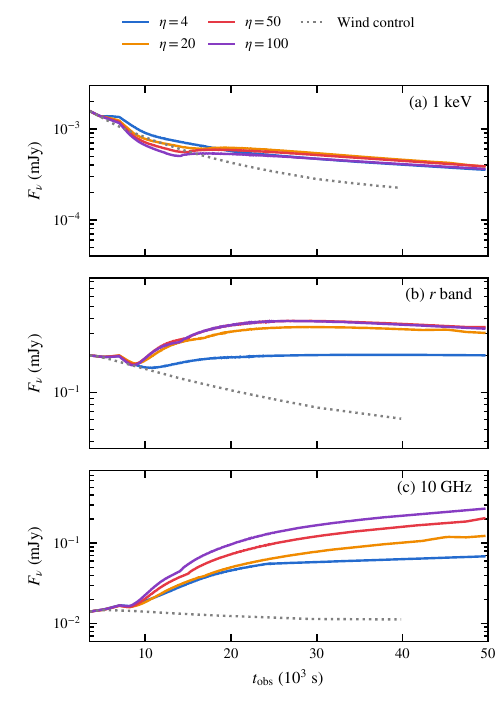}
\caption{Total multiband light curves for four density contrasts and the continuous-wind control. Shell parameters, microphysics and the opening angle $\theta_j=0.2$ rad are shared; the wind control is shown through 40 ks. The optical recovery is broad and shallow for $\eta=4$ and becomes a distinct bump at larger contrasts. The optical peaks are similar in height for $\eta=50$ and 100. The 100-fold model turns over earlier.}
\label{fig:factors}
\end{figure}

\section{Multiband afterglow emission}
\label{sec:results}
\subsection{Overall response and emitting components}
\label{sec:overview}
\label{sec:components}

The fourfold jump produces a broad optical shoulder with a shallow late upturn (Fig.~\ref{fig:overview}(c,d)). The radio excess lasts longer, while the X-ray flux continues to fall more slowly than in the continuous wind.

\begin{figure}[tb]
\centering
\includegraphics[width=\linewidth]{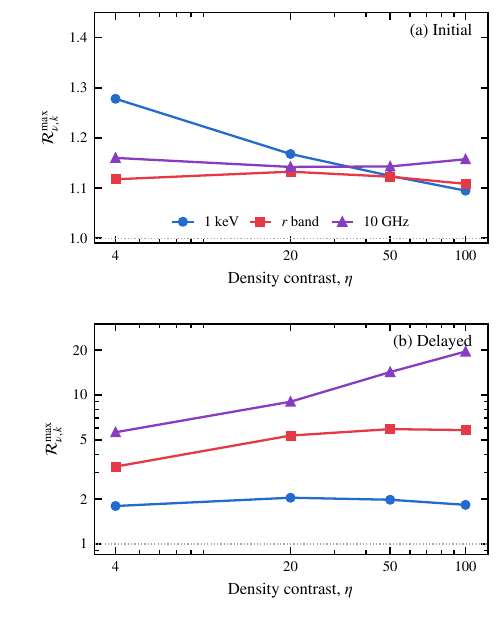}
\caption{Maximum flux ratio relative to the simultaneous wind-control flux (Eq.~\eqref{eq:16}). The ordinate is linear for the initial window (4.4--8.0 ks) and logarithmic for the delayed window (10--40 ks). Colours and symbols distinguish the three bands. The statistic is defined by each time window and therefore need not coincide with an absolute light-curve peak; some radio models are still rising at the final time.}
\label{fig:enhancement}
\end{figure}

Previously shocked wind supplies most of the initial optical flux (Fig.~\ref{fig:overview}(d)). This earlier component fades as its electrons undergo synchrotron and adiabatic cooling and as the fraction of wind not yet processed by RS$_2$ decreases. The FS continues to inject electrons into the newly shocked external layer. That layer supplies most of the initial excess over the wind-only light curve, but at first grows too slowly to offset the fading wind. The total optical flux reaches a shallow minimum, then turns up as the newly swept-up material takes over. The RS-related contribution remains much fainter than that from the newly swept-up material during the recovery.

The same outer layer comes to dominate the X-ray emission, but its X-ray flux declines during the optical rise. At 10 GHz in the fourfold encounter, the RS-related component contributes appreciably as the emission from newly swept-up material grows and eventually dominates. Section~\ref{sec:interpretation} relates these differences to the electron histories and evolving spectrum.

\begin{figure*}[t]
\centering
\includegraphics[width=\linewidth]{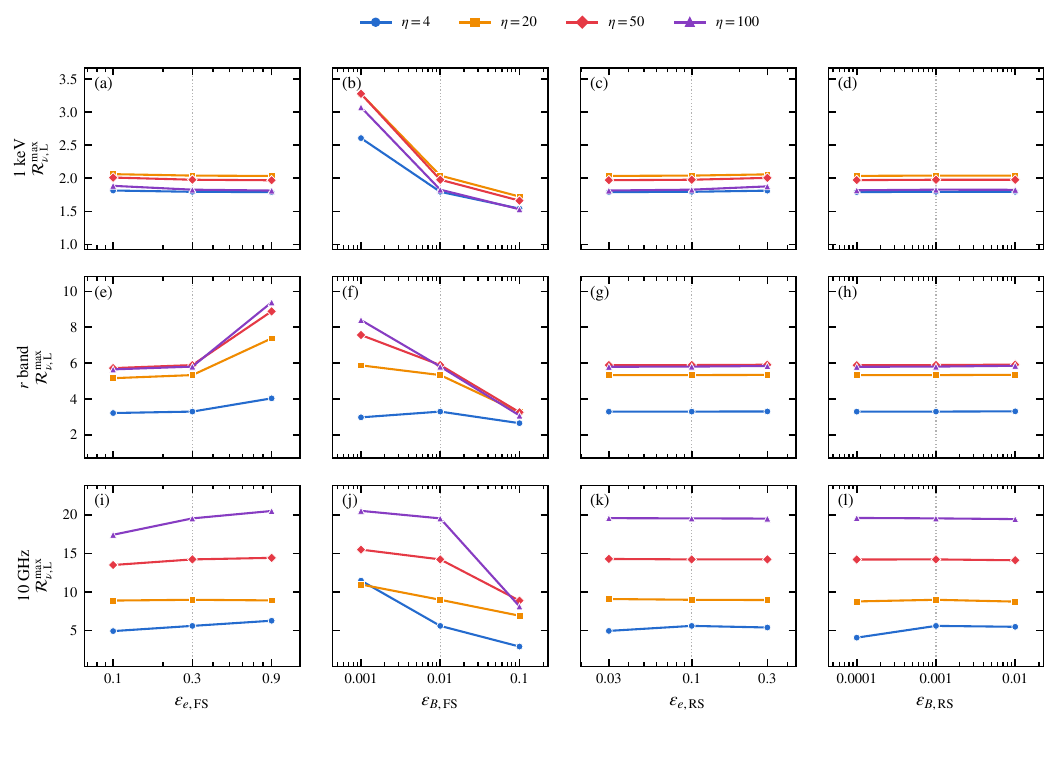}
\caption{Dependence of the delayed-window maximum relative enhancement on microphysical parameters. Rows show X-ray, optical and radio emission; columns vary the FS electron and magnetic parameters and their RS counterparts. The sampled values are $\epsilon_{e,\rm FS}=0.1,0.3,0.9$, $\epsilon_{B,\rm FS}=10^{-3},10^{-2},10^{-1}$, $\epsilon_{e,\rm RS}=0.03,0.1,0.3$ and $\epsilon_{B,\rm RS}=10^{-4},10^{-3},10^{-2}$. Other parameters have their baseline values (vertical dotted lines). Colours and symbols identify density contrasts. Electron evolution and radiation are recalculated on the same adiabatic hydrodynamic background for each point; FS changes also apply to the wind control. Connecting lines guide the eye.}
\label{fig:micro}
\end{figure*}

\subsection{Dependence on density contrast}
\label{sec:contrast}

For the fiducial microphysical parameters, the broad optical shoulder at $\eta=4$ gives way to a distinct rise and fall in the stronger encounters (Fig.~\ref{fig:factors}(b)). The largest increase in absolute optical peak flux occurs between $\eta=4$ and 20. At $\eta=50$ and 100 the peaks have nearly the same absolute flux, and the 100-fold model turns over earlier.

At 10 GHz the light curves separate further with increasing density contrast and some are still rising at the end of the interval. At 1 keV the encounter mainly flattens the decline (Fig.~\ref{fig:factors}(a,c)).

To compare the encounter response across bands with different baseline decay rates, we define
\begin{equation}
\mathcal R_\nu(t)=\frac{F_{\nu,\rm jump}(t)}{F_{\nu,\rm wind}(t)},
\qquad
\mathcal R_{\nu,k}^{\max}=\max_{t\in W_k}\mathcal R_\nu(t),
\label{eq:16}
\end{equation}
where $W_k$ is either 4.4--8.0 ks or 10--40 ks. Figure~\ref{fig:enhancement} shows the maximum of the jump-to-wind ratio in each window, with the two fluxes evaluated at the same observer time. In the first interval of the fourfold encounter, the FS begins sweeping up the denser external medium while the previously shocked wind still supplies most of the optical light (Fig.~\ref{fig:overview}(d)). The extra emission makes only a small change to the total. Later, material swept up beyond the jump dominates the optical emission. The FS continues to inject electrons into this layer as the reflected shock propagates through it. Against a fading wind afterglow its excess is much larger, particularly in the optical and radio. The ratio includes both the density increase and the subsequent change from a wind to a uniform density profile. The late optical and radio ratios are largest at the end of the interval, even in cases where the absolute optical flux has already turned over.

\begin{figure*}[t]
\centering
\includegraphics[width=\linewidth]{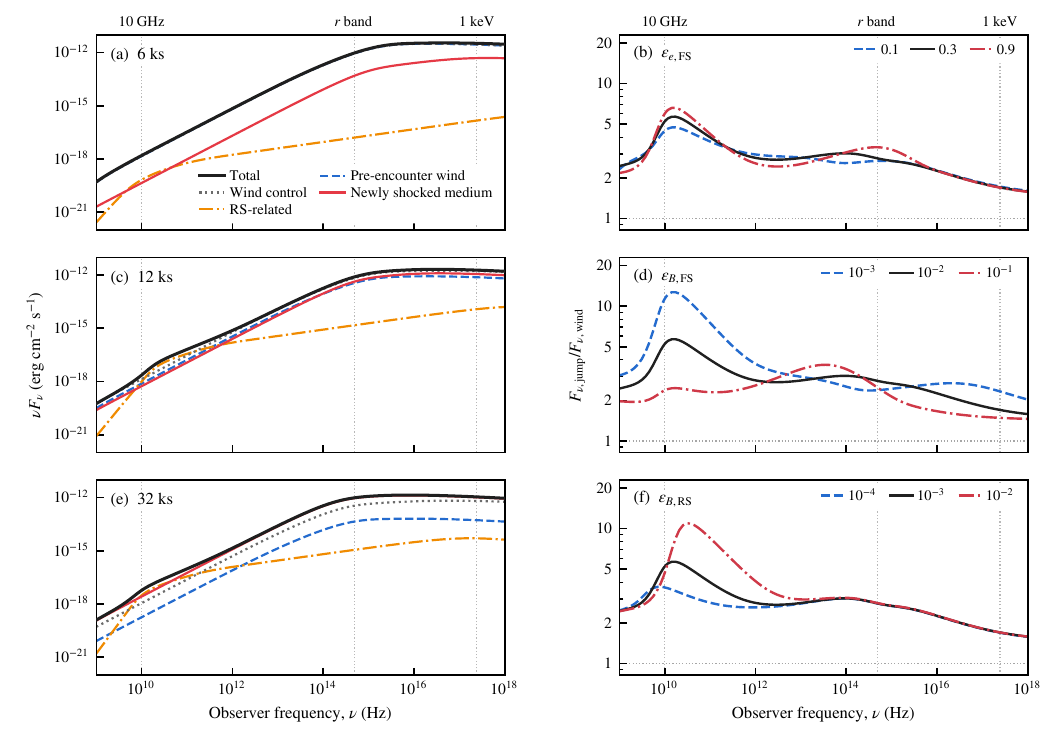}
\caption{Observer-frame spectra for the fourfold density jump and the continuous-wind control ($\theta_j=0.2$ rad). Panels (a), (c) and (e) show the total spectrum, its three emitting components and the wind control at 6, 12 and 32 ks for the fiducial microphysics. Panels (b), (d) and (f) show the ratio of the jump and wind spectra at 32 ks, varying one of $\epsilon_{e,\rm FS}$, $\epsilon_{B,\rm FS}$ and $\epsilon_{B,\rm RS}$, respectively. The solid black curve on the right uses the same parameters as panel (e). Each FS parameter is varied in both models. The RS parameter affects only the jump model. Spectra are averaged over 1 ks. Vertical dotted lines mark 10 GHz, the $r$ band and 1 keV.}
\label{fig:spectra}
\end{figure*}

\subsection{Dependence on microphysical parameters}
\label{sec:micro}

We assume unmagnetized ejecta in the hydrodynamic calculation and use the downstream magnetic energy fraction $\epsilon_B$ to set the field for synchrotron emission. We assign separate fiducial values of the electron energy parameter $\epsilon_e$ and $\epsilon_B$ to the forward and reverse shocks. We vary one parameter at a time to assess how electron injection and the downstream field affect their relative contributions. The fiducial magnetic energy fraction is smaller for the RS (Table~\ref{tab:micro}), and the RS scan extends to the fiducial FS value.

Figure~\ref{fig:micro} shows the maximum of the jump-to-wind flux ratio over the late window. The right column of Fig.~\ref{fig:spectra} shows the jump-to-wind spectral ratio for the fourfold model at 32 ks. Each model retains its own hydrodynamic evolution throughout the scan. A change in an FS parameter applies to both FS populations in the jump model and to its wind control, while a change in an RS parameter applies only to the RS-related component of the jump model. The scan holds the flow adiabatic, including at the highest electron energy fraction.

In the left column of Fig.~\ref{fig:spectra}, the optical emission is dominated by previously shocked wind at 6 ks and by material swept up beyond the jump at 32 ks. By 32 ks the RS-related contribution at 10 GHz is comparable to that of the newly swept-up material. In the optical it is orders of magnitude fainter. This difference explains why varying the RS parameters has little effect on the total optical or X-ray enhancement, while the radio enhancement can change appreciably, particularly for the fourfold encounter (Figs.~\ref{fig:micro} and \ref{fig:spectra}(f)).

The maximum ratio at 1 keV changes little with $\epsilon_{e,\rm FS}$ (Fig.~\ref{fig:micro}(a)). Increasing $\epsilon_{e,\rm FS}$ raises the injection energy in both the jump and wind models. Above the injection and cooling breaks the flux scales as $F_\nu\propto F_{\nu,\max}\nu_m^{(p_e-1)/2}\nu_c^{1/2}$ at fixed frequency \citep{SariPiranNarayan98}. When both spectra are on this branch, much of their response cancels in the ratio, as the close curves around 1 keV in Fig.~\ref{fig:spectra}(b) illustrate. The $r$ band samples a more curved part of the spectrum, where the two fluxes respond differently.

Varying the FS magnetic fraction affects both emission and cooling. At fixed downstream internal energy density $B'\propto\epsilon_{B,\rm FS}^{1/2}$. An electron of a given energy radiates at higher frequency in the stronger field and loses energy faster, with $t'_{\rm syn}\propto (B'^2\gamma_e)^{-1}$. The jump and continuous-wind models have different magnetic-field and injection histories, so their fluxes at a given frequency need not change by the same factor. Figure~\ref{fig:spectra}(d) shows the effect at 32 ks for $\eta=4$. Raising $\epsilon_{B,\rm FS}$ reduces the jump-to-wind flux ratio at both 10 GHz and 1 keV. In the optical the intermediate magnetic fraction gives the largest ratio. The fourfold model shows the same ordering in Fig.~\ref{fig:micro}(f), which takes the maximum over the full late interval.

\section{Discussion}
\label{sec:discussion}
\subsection{Origin of the delayed rebrightening}
\label{sec:delay}

In the fourfold encounter, the density jump slows the front while the rear ejecta retain much of their speed. RS$_2$ travels through the shocked wind to the dense ejecta, where it launches the IFS. The IFS begins to accelerate the newly shocked external layer as it crosses CD$_2$ (Fig.~\ref{fig:profiles}) and later reaches the FS. The time for the two waves to travel separates the initial deceleration from the recovery of the fluid near the FS in the laboratory frame (Figs.~\ref{fig:trajectories} and \ref{fig:dynamics}).

Photon arrival times spread this response over an interval in the observed light curve. For an on-axis observer, photons emitted at the same laboratory time and radius arrive later from the jet edge than from the axis. Equation~\eqref{eq:15} gives this axis-to-edge arrival-time difference as
\begin{equation}
\Delta t_{\rm edge}=(1+z)\frac{R(1-\cos\theta_j)}{c}
\simeq(1+z)\frac{R\theta_j^2}{2c},
\label{eq:18}
\end{equation}
for emission at radius $R$. The effective angular spread in arrival times depends on Doppler weighting. When the beaming angle is smaller than $\theta_j$, most of the flux arrives from directions much closer to the axis than the edge.

The reflected compression changes the representative magnetic field and Doppler boost of the newly shocked layer as the FS continues to inject electrons in the denser medium. This layer supplies most of the delayed optical emission (Fig.~\ref{fig:overview}(d)). The evolving emission from electrons injected at different times and the spread in photon arrival times both broaden the observed response.

\subsection{Why the reverse shock is optically faint}
\label{sec:analytic}

Much of the ejecta mass is concentrated in the spike, yet its direct RS optical emission is weak. The large particle number is offset by the low energy dissipated per particle. To estimate the balance, we use the shell mass and shock jump conditions, approximating the spike as a uniform layer of laboratory width $\Delta_{\rm sp}=\zeta\Delta_{\rm init}$ moving with $\Gamma_u\simeq\Gamma_{\rm ref}$. The mass budget gives $M_{\rm sp}\simeq E_{\rm iso}/[(\Gamma_4-1)c^2]$ and $n'_{\rm sp}=M_{\rm sp}/(4\pi R_{\rm T}^2\Gamma_u\Delta_{\rm sp}m_p)$.

To estimate the strength of the transmitted shock, we treat the moving spike and the stationary external medium beyond $R_{\rm T}$ as the two upstream states of a local double-shock problem. The pressure supplied by the forward shock then sets the pressure that the transmitted shock must produce in the dense ejecta. The subscripts $r$ and $f$ denote the shocked ejecta and the forward-shocked reference state. In this approximation the two downstream states meet at one contact and share its pressure and velocity. The simulated flow in Fig.~\ref{fig:profiles} also contains the reflected shock between the spike and the FS. We neglect the residual upstream pressures and adopt an adiabatic index of $4/3$. Pressure balance then gives
\begin{equation}
\begin{aligned}
 (\Gamma-1)(4\Gamma+3)n_1
  &=(\gamma_{\rm rel}-1)(4\gamma_{\rm rel}+3)n'_{\rm sp},\\
 \gamma_{\rm rel}&=\Gamma_u\Gamma(1-\beta_u\beta),
 \qquad n_1=\frac{\eta A}{R_{\rm T}^2}.
\end{aligned}
\label{eq:pressure}
\end{equation}
At fixed shell mass and velocity, $n'_{\rm sp}/n_1\propto(\eta\zeta)^{-1}$. In the reference solution, a narrower spike requires less energy per particle to match the shocked external pressure, whereas a larger density jump strengthens the transmitted shock. In the fourfold example the transmitted shock dissipates little energy per particle and injects electrons at much lower energies than the FS (Eq.~\eqref{eq:14}).

The RS injection frequency therefore lies far below the optical band. For this local analytic estimate, we use synchrotron cooling alone with a characteristic age $t'_{\rm dyn}=R_{\rm T}/(\Gamma c)$. The optical band samples the declining, slow-cooling RS spectrum and lies near the cooling and injection breaks of the forward-shock reference. The spectral factors follow from the standard synchrotron spectrum \citep{SariPiranNarayan98} and are given in Appendix~\ref{app:estimate}. The time-dependent numerical calculation additionally follows adiabatic losses and the injection history.

We use the shell mass to set the number of accelerated electrons for the reverse shock. For the forward-shock reference, the external density just beyond the jump sets the local downstream state, and the wind mass swept up inside $R_{\rm T}$ sets the reference electron number. We write $F_{\nu,i}=F_{\nu,\max,i}\mathcal S_i(\nu)$. Since $F_{\nu,\max}\propto N_e\Gamma B'$, the flux ratio is
\begin{equation}
\begin{aligned}
\frac{F_{\nu,r}}{F_{\nu,f}^{\rm ref}}
 &=\frac{\xi_{e,r}}{\xi_{e,f}}
 \frac{E_{\rm iso}}{4\pi m_p A R_{\rm T}(\Gamma_4-1)c^2}\\
 &\quad\times\left(\frac{\epsilon_{B,r}}{\epsilon_{B,f}}\right)^{1/2}
 \frac{\mathcal S_r(\nu)}{\mathcal S_f(\nu)}.
\end{aligned}
\label{eq:fluxratio}
\end{equation}
For $\eta=4$ and $\zeta=1$, Eq.~\eqref{eq:fluxratio} gives an $r$-band flux ratio of order $10^{-3}$. The RS-related contribution is comparably faint relative to the FS-related emission during the optical recovery in the fourfold calculation (Fig.~\ref{fig:overview}(c,d)). The dense ejecta can thus supply energy to the forward flow while radiating mainly at lower frequencies.

\subsection{Density contrast and multiband behaviour}
\label{sec:interpretation}

For the fiducial microphysical parameters, the 50- and 100-fold jumps reach almost the same absolute optical peak flux, and the 100-fold model turns over earlier (Fig.~\ref{fig:factors}(b)). At larger external density the FS sweeps up more electrons per unit radius. The newly shocked layer reaches a lower mean Lorentz factor at larger $\eta$ (Fig.~\ref{fig:dynamics}). The slower flow can reduce the energy imparted to each newly shocked particle and the Doppler boost. The reflected shock subsequently accelerates the forward layer as sweep-up continues. These competing effects offer a physical explanation for the small change in peak height between the two strongest encounters.

Figure~\ref{fig:micro}(f) compares the maximum optical jump-to-wind flux ratio within the delayed time window. At the lowest $\epsilon_{B,\rm FS}$ the 100-fold encounter gives the larger maximum ratio. The ratios are nearly equal at the fiducial value, and the 50-fold ratio is slightly higher at the largest magnetic fraction. The two encounters have different injection and velocity histories. Within each encounter, varying $\epsilon_{B,\rm FS}$ changes the field, shifting $\nu_m\propto\delta B'\gamma_m^2$ and changing the rate at which the electrons cool. At each magnetic fraction, both encounters are compared with the same wind light curve, with the jump and wind fluxes evaluated at the same observer time. The maximum ratio can occur at different times in the two encounters.

For synchrotron emission, the three bands sample different parts of the evolving electron populations. Radio-emitting electrons have longer synchrotron cooling times than optical- and X-ray-emitting electrons, but their energies also decrease through adiabatic expansion. The extended radio emission therefore reflects the accumulated injection history modified by both cooling processes, the evolving magnetic field and self-absorption. In the fourfold encounter, the RS-related component contributes appreciably at 10 GHz alongside emission from material swept up beyond the jump (Fig.~\ref{fig:overview}(f)). X-ray-emitting electrons have shorter synchrotron cooling times and are more sensitive to recent injection, whereas lower-energy emission can retain contributions from earlier injection. In Fig.~\ref{fig:overview} the newly shocked layer already fades at 1 keV while its optical emission is still rising. The different cooling times help explain how one emitting layer can produce both trends.

\subsection{Relation to previous studies and observational implications}
\label{sec:context}

Calculations of wind-termination encounters in the BM regime found smooth optical transitions \citep{NakarGranot07,vanEerten09}. \citet{MelianiKeppens07} resolved the structure of the ejecta during a wind-termination encounter before BM self-similarity. \citet{SariPiran95} noted that a disturbance launched at an external density jump can reflect again from the shell.

\citet{Geng14} found that a density jump could produce a short plateau even at early observer times in their decelerating blast-wave models. In our coasting models, the stronger jumps produce a distinct delayed optical peak dominated by material swept up beyond the density jump.

Reflected shocks also arise when a reverse shock encounters dense structure formed within stratified ejecta. \citet{Hascoet2017} associated the X-ray flare with emission from the reflected shock itself. \citet{LambertsDaigne18} showed that a reflected shock can catch up with and accelerate the external FS, and \citet{Ayache2020} found rebrightening of the external FS in their simulations. In our models, RS$_1$ compresses the ejecta during wind sweep-up. The density jump later drives RS$_2$ through the shocked wind and into the dense layer. The reflected shock then reaches a forward region that is already sweeping up the denser medium.

Joint radio, optical and X-ray observations can help test this interpretation. Radio monitoring can help constrain the contribution from material processed by the reverse shock, which is appreciable in the fourfold model. The optical peak mainly traces newly swept-up external material, and the optical-to-X-ray spectrum supplies a complementary constraint on the electron distribution. The spectral discrepancies in the density-jump interpretation of EP241217a \citep{Zhou2026} illustrate the value of this comparison alongside the light-curve morphology.

For the fourfold encounter, the opening-angle comparison in Appendix~\ref{app:angles} varies the angular integration at fixed radial dynamics. An optical rise persists both for a narrow jet already within the initial beaming cone and for the adopted wider jet, whose bright axial region lies well inside its boundary.

\section{Conclusions}
\label{sec:conclusions}

We simulated a coasting shell crossing a density jump placed well inside its nominal deceleration radius, following the one-dimensional relativistic hydrodynamics and the resulting multi-band emission. The jump drives a second reverse shock whose reflection off the dense ejecta re-accelerates the forward-shocked fluid, producing a delayed afterglow rebrightening.
The optical light curve develops a delayed peak, the radio enhancement lasts longer, and the X-ray decline becomes shallower. The optical peak comes from material swept up beyond the jump, whereas the reverse-shocked ejecta contribute negligibly in the optical but remain an appreciable radio source. A fourfold jump gives a broad, shallow shoulder, stronger jumps give distinct bumps, and the optical peak flux is nearly the same for contrasts of 50 and 100.

Such a rebrightening is expected where a slowly coasting jet meets a weak stellar wind, since a low Lorentz factor pushes the deceleration radius outward while a weak wind places the termination shock at a small radius. The encounter then happens before substantial deceleration and imprints a visible bump, in contrast to the smooth response of a self-similar blast wave.

These events should be recognizable from their light curves. A delayed optical peak accompanied by a radio enhancement and a flattening X-ray decline, without requiring renewed central-engine activity, points to a density jump rather than to energy injection or outflow collisions. The decisive observations are high-cadence radio, optical and X-ray monitoring around the expected encounter time. Radio matters most here, since the enhancement lasts longest and is most sensitive to the reverse-shocked ejecta, while the optical-to-X-ray spectrum constrains the electron distribution. Future high-cadence follow-up will show whether this signature is borne out.

The calculations are one-dimensional and unmagnetized, assume a uniform top-hat jet viewed on-axis, and treat the density jump as a sharp step. We will explore two-dimensional relativistic hydrodynamics, a smooth wind-to-ISM profile, and magnetized ejecta in the future work.

\section*{Data availability}
The simulation outputs and analysis scripts are retained by the authors. Requests for access should be addressed to the corresponding authors.

\begin{acknowledgements}
This study is partially supported by the National Natural Science Foundation of China (grant Nos. 12622309, 12273113, 12321003, 12393812, 12393813), and the Strategic Priority Research Program of the Chinese Academy of Sciences (grant No. XDB0550400).
J.-J.G. acknowledges support from the Youth Innovation Promotion Association (2023331).
Project Supported by the Specialized Research Fund for State Key Laboratory of Radio Astronomy and Technology.
\end{acknowledgements}

\onecolumn
\begin{appendix}
\setlength{\multicolsep}{0pt}
\begin{multicols}{2}
\leftlinenumbers
\section{Spectral factors in the optical estimate}
\label{app:estimate}

The estimate in Sect.~\ref{sec:analytic} assigns most of the ejecta mass to a uniform spike, with negligible residual pressure compared with the newly shocked pressure. Solving Eq.~\eqref{eq:pressure} determines the common downstream internal energy density $e'=(\Gamma-1)(4\Gamma+3)n_1m_pc^2$. Equal pressure gives
\begin{equation}
\begin{aligned}
 \frac{B'_r}{B'_f}&=\left(\frac{\epsilon_{B,r}}{\epsilon_{B,f}}\right)^{1/2},\\
 \frac{\gamma_{m,r}-1}{\gamma_{m,f}-1}
 &=\frac{\epsilon_{e,r}/\xi_{e,r}}{\epsilon_{e,f}/\xi_{e,f}}
 \frac{\gamma_{\rm rel}-1}{\Gamma-1}.
\end{aligned}
\label{eq:22}
\end{equation}
The accelerated particle numbers used for the comparison are $N_{e,r}=\xi_{e,r}M_{\rm sp}/m_p$ and $N_{e,f}^{\rm ref}=4\pi\xi_{e,f}A R_{\rm T}$. The latter sets the wind-particle scale at the encounter, while the time-dependent numerical calculation follows both the previously shocked wind electrons and those newly injected into the external layer.

For this local estimate, we retain only synchrotron losses and use a single cooling age $t'_{\rm dyn}=R_{\rm T}/(\Gamma c)$. The characteristic synchrotron frequencies are
\begin{equation}
\begin{aligned}
 B'_i&=(8\pi\epsilon_{B,i}e')^{1/2},\qquad
 \gamma_{c,i}=\frac{6\pi m_ec}{\sigma_T B_i'^2t'_{\rm dyn}},\\
 \nu_{m,i}&=\frac{3q_e}{4\pi m_ec}\frac{\Gamma B'_i\gamma_{m,i}^2}{1+z},\qquad
 \nu_{c,i}=\frac{3q_e}{4\pi m_ec}\frac{\Gamma B'_i\gamma_{c,i}^2}{1+z},
\end{aligned}
\label{eq:breaks}
\end{equation}
where $q_e$ is the electron charge. The common bulk-motion conversion is taken to be of order $\Gamma$. For the representative model, the FS optical spectrum lies at $\nu_{c,f}<\nu<\nu_{m,f}$, while the RS spectrum lies at $\nu_{m,r}<\nu<\nu_{c,r}$. Thus \citep{SariPiranNarayan98}
\begin{equation}
 \mathcal S_f=(\nu/\nu_{c,f})^{-1/2},\qquad
 \mathcal S_r=(\nu/\nu_{m,r})^{-(p_e-1)/2}.
\label{eq:spectralfactors}
\end{equation}
Equation~\eqref{eq:fluxratio} then gives the optical flux ratio.

For $\eta=4$ and $\zeta=1$, the pressure balance gives $\Gamma\simeq39$ and $\gamma_{\rm rel}-1\simeq0.036$. The injection Lorentz factors are $\gamma_{m,r}\simeq2.5$ and $\gamma_{m,f}\simeq4.6\times10^3$. The shocked ejecta have roughly a hundred times as many accelerated electrons as the forward-shock reference.

The fields are $B'_f\simeq0.94\,\mathrm G$ and $B'_r\simeq0.30\,\mathrm G$, and the cooling age is $t'_{\rm dyn}\simeq2.1\times10^5\,\mathrm{s}$. The breaks are $\nu_{m,f}\simeq5.9\times10^{14}\,\mathrm{Hz}$, $\nu_{c,f}\simeq4.7\times10^{14}\,\mathrm{Hz}$, $\nu_{m,r}\simeq5.3\times10^7\,\mathrm{Hz}$ and $\nu_{c,r}\simeq1.5\times10^{16}\,\mathrm{Hz}$.
\rightlinenumbers
At $\nu\simeq4.8\times10^{14}\,\mathrm{Hz}$ the resulting flux ratio is approximately $1.2\times10^{-3}$.

The spike width sets the upstream density, while the cooling age determines the locations of the cooling breaks. Both enter the numerical coefficient of this estimate, which uses the cold-upstream jump conditions and the same approximate weak-RS injection prescription as the numerical radiation model. The nearby FS cooling and injection breaks also make the optical coefficient sensitive to the assumed cooling age. Unlike the numerical electron evolution, this estimate does not follow adiabatic losses or the full injection history, so the comparison is restricted to the order of magnitude. The low RS injection frequency accounts for the weak optical contribution in both the estimate and the numerical calculation.

\section{Opening-angle dependence}
\label{app:angles}

\begin{figure}[!hb]
\centering
\includegraphics[width=0.84\linewidth]{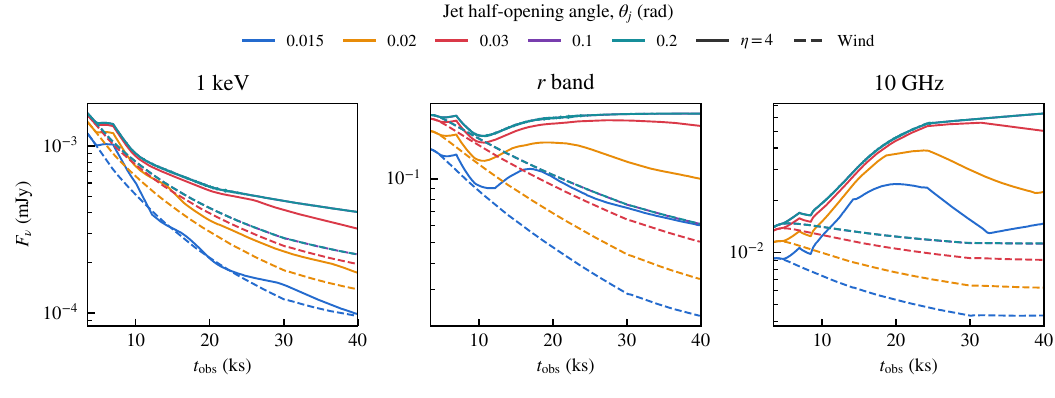}
\caption{Absolute light curves for the fourfold density encounter (solid) and a continuous wind (dashed) for five jet half-opening angles, all viewed on-axis. Each same-colour pair shares the same opening angle and microphysics. Only the angular extent of the integration changes between colours.}
\label{fig:angles}
\end{figure}

The opening angle matters in two ways. As the emitting fluid slows, its emission is beamed into a wider cone, so a larger portion of the jet can contribute appreciably to the observed light. The jet edge can also communicate laterally with the region near the line of sight, a dynamical effect absent from a radial calculation. Figure~\ref{fig:angles} varies the half-opening angle at fixed radial flow and isotropic-equivalent energy for $\eta=4$. Each solid curve has a continuous-wind control at the same angle.

The narrowest cone tests whether a newly visible annulus is required for a bump. Even the unshocked shell, with $\Gamma_4=62.4$, has $1/\Gamma_4>0.015$ rad. Prior to the encounter the slower FS downstream therefore already beams towards the observer from across the full angular extent of this jet. Deceleration changes the Doppler weight of those directions through Eq.~\eqref{eq:15}. The optical curve for $0.015$ rad in Fig.~\ref{fig:angles} still turns upwards without any increase in the angular extent of the jet within the beaming cone.

The nearly coincident light curves at 0.1 and 0.2 rad show that the intervening angular interval contributes little to the flux during the fourfold encounter for the adopted radial flow. For $\theta_j=0.2$ rad, the emitting fluid satisfies $\Gamma\theta_j>1$ during the encounter, placing the bright axial region inside the jet edge. The importance of lateral communication also depends on the distance that disturbances can travel over the encounter. At later times, as $1/\Gamma$ approaches the jet angle, the edge can steepen the observed decline and pressure gradients can drive lateral spreading \citep{GranotPiran12}. Following that evolution requires multidimensional hydrodynamics.
\end{multicols}

\end{appendix}

\end{document}